\documentclass[
 reprint,
superscriptaddress,
 amsmath,amssymb,
 aps,
 prl
]{revtex4-2}

\usepackage[bookmarks,colorlinks,citecolor=blue,linkcolor=blue,urlcolor=blue]{hyperref}
\usepackage{graphicx}
\usepackage{dcolumn}
\usepackage{bm}
\usepackage{subfigure}
\usepackage{float}
\usepackage{siunitx}

\begin{document}

\preprint{APS/SDS-Foams}

\title{Emergence of Lognormal and Power-Law Distributions in Avalanche Processes in Liquid Foams}

\author{Supreeth Sundar}
\affiliation{School of Engineering, The University of Edinburgh, Edinburgh EH9 3FB, United Kingdom}

\author{Christopher Ness}
\affiliation{School of Engineering, The University of Edinburgh, Edinburgh EH9 3FB, United Kingdom}

\author{John R. Royer}
\affiliation{School of Physics and Astronomy, The University of Edinburgh, Edinburgh EH9 3FD, United Kingdom}

\author{Vasileios Koutsos}
\email{vasileios.koutsos@ed.ac.uk}
\affiliation{School of Engineering, The University of Edinburgh, Edinburgh EH9 3FB, United Kingdom}

\date{\today}

\begin{abstract}

We investigate the microscopic origin of force drops during breakup of a liquid foam bridge using adhesion tensiometry.
As the bridge slowly stretches, the measured tension exhibits intermittent force drops. Simultaneous imaging shows these drops correlate with localized bubble rearrangements. The character of the force drop statistics changes with foam age, with fresh foams following a lognormal distribution,
 transitioning to a power-law in aged foams. 3D bubble simulations corroborate the observed statistics. We introduce a network model where bubble-contact failures redistribute stress through a network of evolving connectivity, revealing how network connectivity and dissipation drive a transition from lognormal to power-law statistics.
\end{abstract}

\maketitle

Liquid foams exhibit complex mechanical responses arising from the interplay between interfacial tension, dissipation, and discrete bubble rearrangements~\cite{PhysRevLett.91.188303,DenisWeaire_2003}. Understanding how microscopic dynamics translate into the macroscopic response remains a general challenge in soft matter physics~\cite{intro2}, an issue particularly accentuated in foams due to the topological changes associated with bubble deformation and rearrangement~\cite{Gopal_1995_NonlinBubble,RITACCO2020102282}.
Intermittent stress drops,
reminiscent of avalanches in jammed particle systems~\cite{Chakraborty2009},
are commonly observed in sheared two-dimensional foams~\cite{Lauridsen_2002_stressRel2D,Pratt_2003_stresslfluc,Kabla_2007_qs_foam_rheo,Tainio_2021_T1dryfoam}.
However,
experiments with three-dimensional foams tend to focus on the bulk rheology~\cite{Denkov_2012_foamRheo} where bubble-scale events become obscured.
Given the differences in topology and modes of bubble rearrangement in 2D and 3D foams,
it is not straightforward to translate results from model 2D systems to practical 3D ones~\cite{cox}.
In applications (e.g. shaving) where foams are highly confined,
it is not the bulk rheology but these localized, intermittent dynamics~\cite{3PhysRevResearch.7.023013} that ultimately govern product performance.

In this Letter, we experimentally investigate the dynamics in a 3D foam during the breakup of a narrow liquid foam bridge. Combining high-resolution force measurements with simultaneous imaging, we identify distinct drops in the bridge tension associated with bubble-scale rearrangements. Contrary to earlier work~\cite{dominguez2020scaling, kawasaki1996self, RITACCO2020102282}, we find lognormal statistics implying multiplicative processes~\cite{GUERRERO2020e04266} in the foam structure rather than pure critical behavior. The distribution of the sizes of force drops changes from lognormal to power-law in aged foams. Using soft-particle simulations and a random network model with triggered avalanches to complement our experiments, our results suggest that this transition arises from reductions in network connectivity and viscous dissipation in aged foams.

\begin{figure*}
\centering
\includegraphics[width=\linewidth]{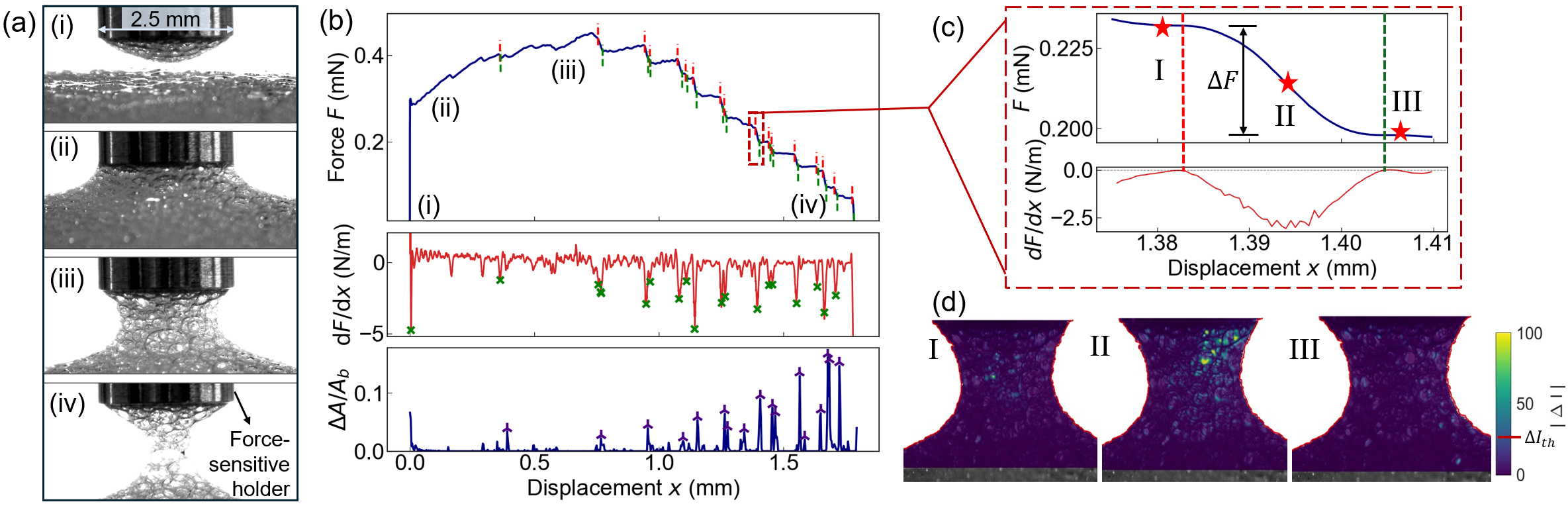}
\caption{\label{fig1} Adhesion tensiometry of foam bridge breakup.
(a) Bridge formation and stretching in a fresh foam:  (i) upper probe and reservoir prior to initial contact (at which displacement $x=0$) and evolution of the bridge at
(ii) $x=\SI{0.15}{\milli\meter}$, (iii) $x=\SI{0.6}{\milli\meter}$ and (iv) $x=\SI{1.6}{\milli\meter}$ as the bottom reservoir is lowered.
(b) Top: Corresponding force curve $F(x)$ with images from (a) marked.
Dashed vertical lines: start (red) and end (green) of detected force-drop events.
Middle: Corresponding derivative ${\rm d}F/{\rm d}x$ with minima used to identify force drops highlighted (green crosses).
Bottom: Relative area fraction of intensity hotspots.
(c) Expanded view of $F(x)$ and ${\rm d}F/{\rm d}x$ for a single force-drop event (red dashed box in (b)), with $\Delta F$ indicated.
(d) Image difference $\Delta I$ between successive frames shown on a false color scale at displacements indicated with red stars in (c), before (I), during (II) and following (III) a force-drop event.
}
\end{figure*}

We prepare wet foams from a 5\% w/v solution of sodium dodecyl sulfate (SDS) in deionized water by repeated injection/ejection cycles of the surfactant solution through a stainless steel needle~\cite{doi:10.1021/la2035517}.
The liquid fraction $\phi _\mathrm{l}$,
estimated from the initial volume of the solution and the final volume of the foam,
is $0.1\lesssim \phi _\mathrm{l}\lesssim 0.15$ for all experiments. 
We use an adhesion tensiometer (DataPhysics DCAT 25) to characterize the foam liquid bridge breakup.
Freshly prepared foam is loaded into a reservoir and a \SI{2.5}{\milli\meter} diameter steel cylinder (with the base pre-wet by the same foam) is brought into contact with the reservoir to form a bridge, before being separated at fixed speed ($v=\SI{50}{\micro\meter\per\second}$) to stretch the bridge until breakup [Fig.~\ref{fig1}(a) (i)-(iv)].
The cylinder is coupled to a force transducer,
allowing us to measure the net axial force $F$ while simultaneously imaging the bridge at an effective frame rate of $\approx 17$ frames/s.
There has been considerable recent interest in using liquid bridge breakup to probe complex fluids in non-rheometric flows~\cite{Louvet_2014_nonlocal,Zhang_2018_soft_jam_elong,Ng_2020_GoCaber}.
To our knowledge this is the first use of a tensiometer in such a setup to enable simultaneous precision force measurements, with our noise floor $\approx\SI{0.6}{\micro\newton}$ estimated from force fluctuations in ambient air.  

There is a sharp jump in the force when the lower reservoir is raised to first make contact with the probe,
defining the origin $x=0$ 
for the stage displacement.
As the reservoir is then lowered to stretch the bridge apart,
$F(x)$ first slowly increases, reflecting the upward pulling of the reservoir interface,
then decreases as the bridge thins and eventually ruptures [Fig.~\ref{fig1}(b), upper panel].
During this process the measured $F(x)$ is not smooth but is instead punctuated by sudden decreases as the displacement is increased.
We identify the location of these force drops from minima in the derivative of the force curve ${\rm d}F/{\rm d}x$ [Fig.~\ref{fig1}(b) middle panel],
then using the shoulder in $F(x)$ immediately before and after each peak we define the magnitude of the force drop $\Delta F$ [Fig.~\ref{fig1}(c)].
We set a lower limit for identifying force drops $\Delta F\geq \SI{3}{\micro\newton}$,
a factor of 5 above the measured noise floor.
Varying the pulling speed $v$ by a factor of 2 in either direction had no significant effect on $F(x)$ or drop size/frequency,
indicating quasistatic bulk foam deformation (see Supplementary Material~\cite{supp}).

Though we cannot fully resolve the 3D bubble network from our 2D images, the image difference $\Delta I = \left|I(t+1)-I(t)\right|$ 
between successive frames is used to detect local changes in the bubble network. The slow, bulk deformation of the bridge gives a weak, spatially uniform $\Delta I$ within the bridge region [Fig.~\ref{fig1}(d)I, III], but around the force drops $\Delta I$ increases significantly, with clearly localized `hotspots' [Fig.~\ref{fig1}(d)II]. The relative area fraction, $\Delta A / A_b$, was calculated as the fraction of the imaged bridge area ($A_b$) undergoing an intensity change above a fixed threshold during each rearrangement. Details of the image analysis are provided in the Supplementary Material~\cite{supp}. The peaks in $\Delta A / A_b$ coincide with nearly all of the detected force drops [Fig.~\ref{fig1}(b) lower panel].
We can thus identify the force drops seen in $F(x)$ as reflecting distinct bubble rearrangements.

\begin{figure}
\centering
\includegraphics[width=\linewidth]{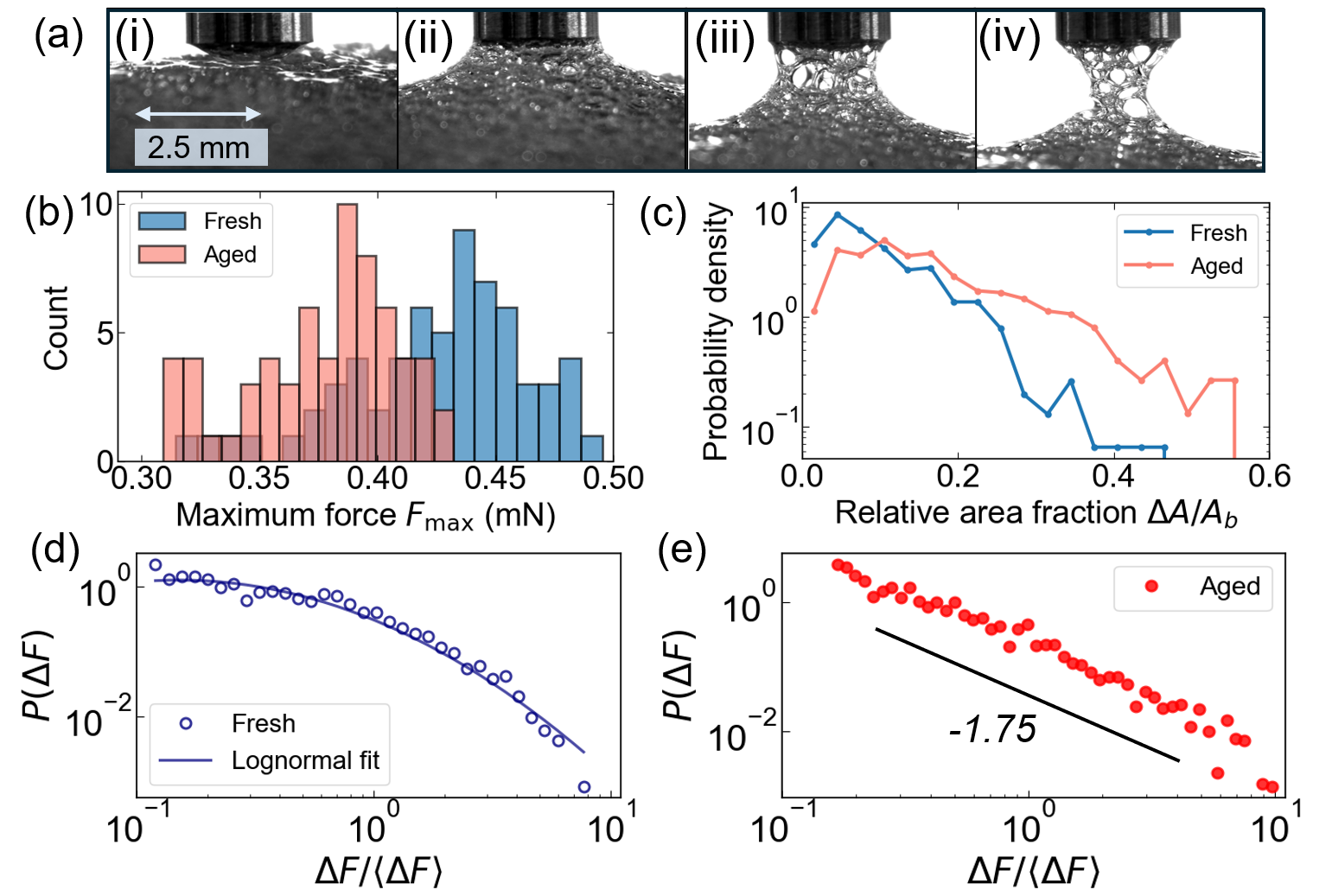}
\caption{\label{fig2}
Force statistics in fresh and aged foams.
(a) Image sequence of an experiment with an aged ($\approx$ \SI{15}{\minute}) foam sample, at (i) before contact ($x=0$), (ii) $x=\SI{1.0}{\milli\meter}$, (iii) $x=\SI{2.1}{\milli\meter}$, and (iv) $x=\SI{2.4}{\milli\meter}$.
(b) Histogram of the maximum force $F_{\rm max}$ from 64 repeat bridge breakup tests each with fresh and aged foams.
(c) Distribution of relative area fraction calculated for drop events ($\approx 550$) from 15 fresh and aged tests each. (d) Distribution of force drop magnitudes $P(\Delta F)$ plotted against $\Delta F/\langle \Delta F\rangle$ ($\langle \Delta F \rangle =\SI{26.58}{\micro\newton}$). The 64 repeat tests give $\approx1200$ measured events. Solid line: Fit to a lognormal distribution with $\mu=-0.622$ and $\sigma =1.125$.
(e) Same as (d), now for 64 repeat tests with aged foams. Mean force drop in aged foams $\langle \Delta F \rangle=\SI{18.72}{\micro\newton}$. Solid line in (e) illustrates a power-law $P(\Delta f)\propto\Delta f^{-1.75}$. 
}
\end{figure}

Conducting multiple bridge breakup tests with freshly prepared foams, we find that bulk characteristics such as the maximum force  are reproducible and rather narrowly distributed ($F_{\rm max} =\SI{0.43 \pm 0.04}{\milli\newton} $) [Fig.~\ref{fig2}(b)]. In a single test, we typically observe $\approx 20$ force drops, with the majority of these occurring on the descending portion of $F(x)$ as the narrow bridge necks down and eventually breaks. The distribution of force drops $P(\Delta F)$ is non-Gaussian [Fig.~\ref{fig2}(d)], with the high $\Delta F/\langle \Delta F\rangle$ tails instead approaching an exponential distribution reminiscent of granular force distributions~\cite{Mueth_1998_granforce}. The full distribution is fit reasonably well as a lognormal in $\Delta f = \Delta F/\langle \Delta F \rangle$:
\begin{equation}
P(\Delta f) = \frac{1}{\sqrt{2 \pi \sigma^2} \Delta f}\exp\left[ -( \ln\Delta f -\mu)^2/(2\sigma^2)\right] \text{.}
\end{equation}
\begin{figure}
\centering
\includegraphics[width=\linewidth]{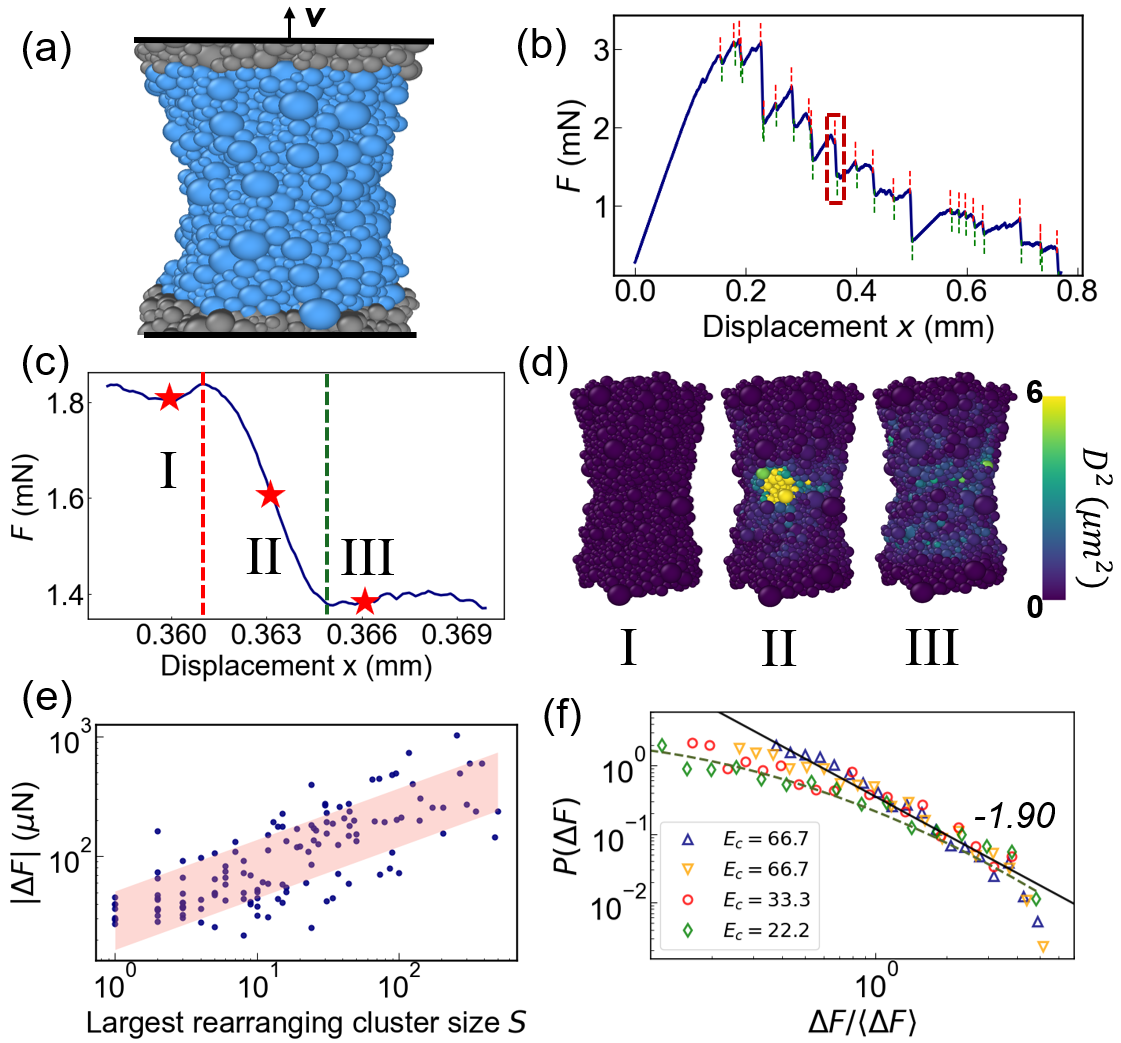}
\caption{\label{fig3}
Soft-particle simulations of foam bridge breakup. (a) Rendered snapshot of the simulation geometry. Gray particles form rigid walls that separate at a fixed velocity $v$. 
(b) Net axial force as a function of the wall displacement $F(x)$ for a single simulation test ($E^*=\SI{20}{\kilo\pascal}$, $\gamma=\SI{30}{\milli\joule\per\metre\squared}$). Force drops are identified by dashed lines as in Fig.~\ref{fig1}(b).
(c) Detailed view of a single force drop (red dashed box from (b)).
(d) Renderings of the bridge neck with particles colored by the non-affine squared displacement $D^2_{\rm min}$, with corresponding displacements labeled in (c).
(e) Force drop magnitude $\Delta F$ from 10 independent simulations ($\approx 150$ events) plotted against the size of the largest rearranging (particles with $D^2_{\rm min} > \SI{2.11}{\micro\meter\squared}$) cluster during the corresponding event. Red band denotes the $\pm1$ SD of the data.
(f) Distribution of force drops $P(\Delta F)$ for varying elastocapillary number $E_\text{c}$, corresponding to $(E,\gamma) = (\SI{20}{\kilo\pascal},\SI{30}{\milli\joule\per\metre\squared})$, $(\SI{40}{\kilo\pascal},\SI{60}{\milli\joule\per\metre\squared})$, $(\SI{20}{\kilo\pascal},\SI{60}{\milli\joule\per\metre\squared})$, and $(\SI{20}{\kilo\pascal},\SI{90}{\milli\joule\per\metre\squared})$. Each case comprises 32 independent simulations ($\approx$ 500 events). Dotted curve: Lognormal fit with  $\mu=-0.926$ and $\sigma =1.562$; Solid line: Power-law $P(\Delta f)\propto\Delta f^{-1.90}$.
}
\end{figure}
Repeating these measurements but now allowing the foam to age in the lower reservoir for \SI{15}{\minute} prior to forming and pulling apart the bridge [Fig.~\ref{fig2}(a)] results in a slight decrease in $F_{\rm max}$ [Fig.~\ref{fig2}(b)], but qualitatively alters the form of $P(\Delta F)$. The non-Gaussian tail becomes even broader than in the fresh foams, exhibiting a power-law drop-off $P(\Delta f)\propto\Delta f^{-\alpha}$ with $\alpha\approx 1.75$ across the measured range of $\Delta f$ [Fig.~\ref{fig2}(e)]. 
This change in statistical behavior should reflect changes in the underlying foam microstructure and stress transmission pathways. As foam ages, there is both liquid drainage and bubble coarsening~\cite{GALVANI2025137661,D3SM00535F}, resulting in a drier, more heterogeneous foam.
Imaging [Fig.~\ref{fig2}(c), \cite{supp}] reveals that fresh foams, characterized by higher liquid content and more homogeneous contact networks, favor localized and weakly correlated rearrangements, as reflected by the sharp peak at the lower end of the $\Delta A/A_b$ distribution. In aged foams, we instead find more correlated, spatially-extended rearrangements, as indicated by the broader distribution with an enhanced tail of large $\Delta A/A_b$. 

Bubble simulations~\cite{Durian_1997_bubblemodel} based on a simplified model of foam dynamics, including only bubble-bubble repulsion and pairwise viscous drag, have played a key role in developing our understanding of the flow and fluctuations~\cite{C5SM01592H} of sheared foams and other soft systems.
Motivated by this,
we use a conceptually similar soft-particle model to quantify the relation between force fluctuations and localized displacements in our foam bridge geometry,
adding cohesion to capture the free surface.
Contacting bubbles thus interact \emph{via} pairwise normal forces  given by the Johnson--Kendall--Roberts (JKR) model~\cite{jkreq}
$
F_{\text{n}} = 4 E^{*} a^{3}/(3 R^{*}) - \sqrt{16 \pi \gamma E^{*} a^{3}} - \eta_n \dot{\delta}.
$
The first two terms, capturing the bubble elasticity and cohesion respectively, depend on an effective bubble modulus $E^*$, a cohesive surface energy $\gamma$, the reduced radius $R^*$, and bubble overlap $\delta$ through the contact area $a$. The final term is velocity-dependent damping to approximate viscous dissipation associated with relative bubble-bubble motion. 
While real bubble-bubble interactions are more complicated~\cite{Besson_2007_bubble_adhesion,Weaire_2017_2d_bubble_int}, this simplified model captures a number of key qualitative features, specifically non-linear bubble stiffness, a size-dependent elasticity with larger bubbles more easily deformed, and hysteretic cohesion with contacting bubbles able to support a tensile force up to a finite separation $\delta_{\rm c}\propto (\gamma \sqrt{R^*}/E^*)^{2/3}$.
Simulations are implemented in LAMMPS~\cite{LAMMPS},
with particle trajectories updated using a velocity-Verlet scheme with the above forces.
We use 4000 particles with radii drawn from a lognormal distribution (motivated by measurements in real foams~\cite{Ildoo_2025_foamsize}),
initialized in a cylindrical bridge
before being pulled apart by fixed upper and lower rigid wall particles separating at velocity $v$ [Fig.~\ref{fig3}(a)]. Full details are provided in the Supplementary Material~\cite{supp}. 
We then extract the transient net axial force $F$ on the upper wall, as in the experiment.
The force curves $F(x)$ follow a similar form [Fig.~\ref{fig3}(b)], though the ascending portion is notably shorter, reflecting the absence of the lower foam reservoir. These force curves are punctuated by abrupt drops similar to those in experiments, and we extract their magnitudes $\Delta F$ [Fig.~\ref{fig3}(c)]. 
To identify localized rearrangements,
we use the Falk--Langer $D^2_{\rm min}$ measure.
Calculating the non-affine squared displacement $D^2_{\rm min}$ for individual particles relative to affine deformation of their neighborhood~\cite{supp}, we find that force drops coincide with localized non-affine rearrangements [Fig.~\ref{fig3}(d)].
Their resemblance to the experimental hotspots supports our interpretation of force drops as localized rearrangements.
We quantify the size of the simulated rearrangement events by computing the number of particles within the largest connected cluster of mobile particles, defined as those with $D^2_{\rm min} > \SI{2.11}{\micro\meter^2}$. 
Plotting $\Delta F$ against this rearrangement cluster size [Fig.~\ref{fig3}(e)],
we find a strong correlation (Spearman correlation coefficient $r_s = 0.78$)
albeit with considerable scatter. Details of the simulation and experimental cluster analyses are provided in the Supplementary Material~\cite{supp}.

The distribution of force drops thus obtained exhibits power-law tails, $P(\Delta f) \propto \Delta f^{-2}$ [Fig.~\ref{fig3}(f)].
We quantify the relative importance of particle elasticity and cohesion in our simulations via a dimensionless `elastocapillary number' $E_{\rm c} = \frac{E^* R^*}{\gamma}$. Decreasing $E_{\rm c}$ either through increasing cohesion $\gamma$ or decreasing elasticity $E^*$ produces a slight turnover at low $\Delta f$, more closely resembling the lognormal distribution obtained with fresh foams.
\begin{figure}
\centering
\includegraphics[width=\linewidth]{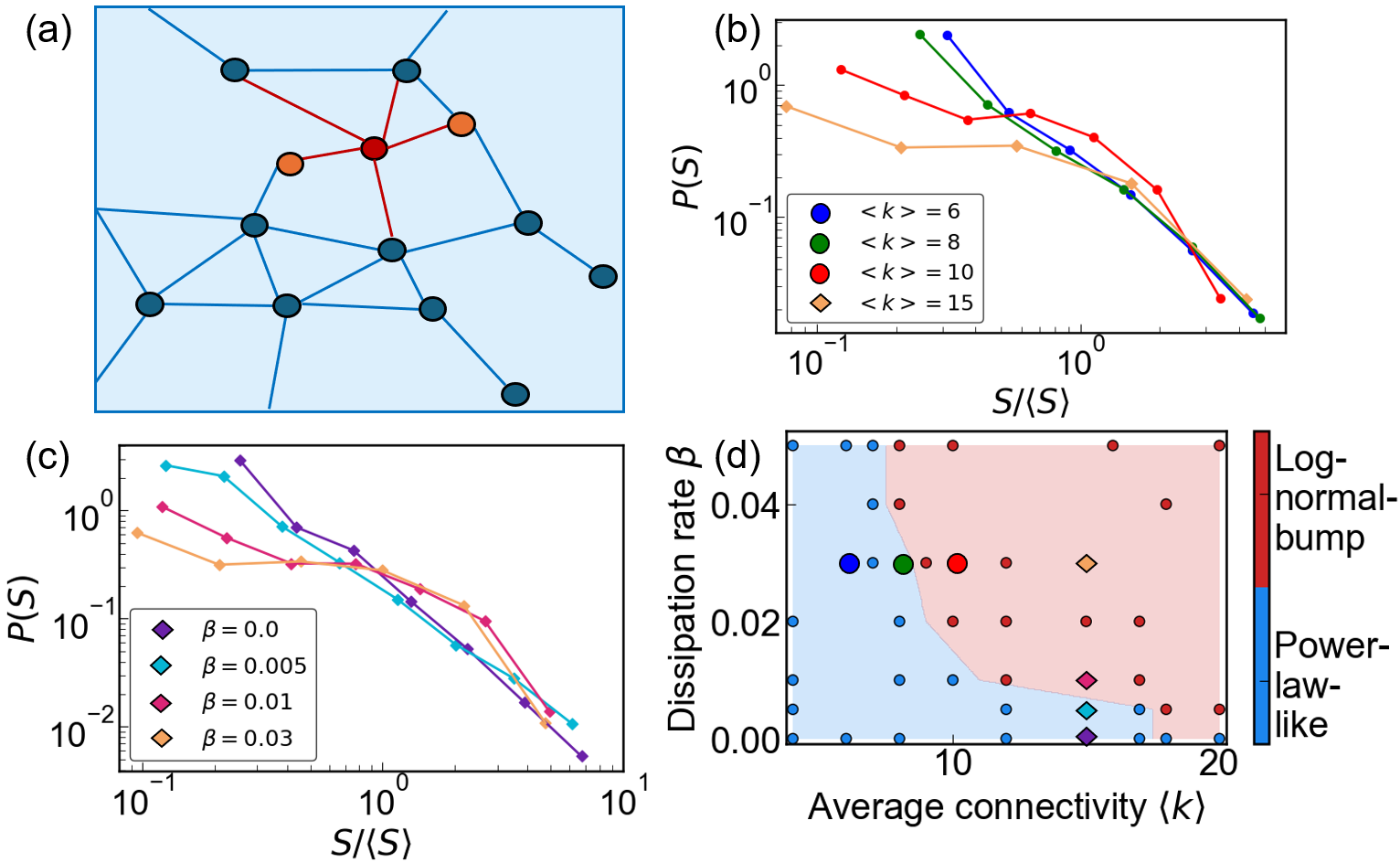}
\caption{\label{fig4}
Network model and avalanche dynamics.
(a) Schematic of the Gilbert random network, where blue nodes and links represent bubble contacts and their mechanical couplings. The red node denotes the initial failure, which triggers failures among neighboring nodes via the red links. The resulting failures (orange nodes) propagate through the network in successive steps. 
(b) Avalanche size distributions $P(S)$ for varying $\langle k \rangle$ for $\beta =0.03$.
(c) $P(S)$ for varying $\beta$ at fixed $\langle k\rangle = 15$.
(d) State diagram denoting power-law-like (blue) and lognormal-like (red) avalanche distributions, with data points shown and transition boundary sketched as a guide to the eye. Colored markers highlight distributions shown in (b,c), with matching colors and symbols.}
\end{figure}
Our simulation results establish a quantitative link between the magnitude of the force drops and the extent of concurrent bubble rearrangements.
Characterizing the extent of rearrangement by an `avalanche size' $S$,  the form of $P(\Delta f)$ must be related to an underlying distribution of avalanche sizes $P(S)$.
Since rearrangements are fast compared with the imposed deformation, we treat avalanches as occurring on a fixed contact network, with deformation triggering local failure.
Stresses in a foam are transmitted through a heterogeneous network of films and Plateau borders~\cite{Koehler_2002_Plateau_border_drain} between contacting bubbles. Local contact failures (e.g., film rupture or bubble slippage) redistribute stress to neighbors over an extended region~\cite{Schott_2025_foam_tomorheo}, with the potential to trigger avalanches through successive failures. 

We finally construct a simplified network model for this avalanche process, inspired by a similar approach to understand fracture events in cytoskeletal mechanics~\cite{10.3389/fams.2020.613962}. We abstract our foam as a Gilbert random network [Fig.~\ref{fig4}(a)], with nodes representing bubble contacts and links reflecting shared mechanical coupling between contacts, allowing extended stress redistribution mediated by liquid films and borders. Avalanches are modeled through an iterative process where failure of single nodes triggers neighboring nodes to fail with probability $p$ in the next iteration. We initially trigger the failure of a single randomly chosen node,
before iterating with a time-dependent failure probability $p(t) = p_0 \exp{(-\beta t)}$ 
until no further failures occur, defining the avalanche size $S$ as the total number of failed nodes.
The quantity $\beta$ can be regarded as a dissipation rate, reflecting stress dissipation through the liquid films as a disturbance propagates through the foam.

To investigate avalanche statistics within this network model, we generate about 1000 avalanches in a network with $N=2000$ nodes,
varying $\beta$ and the average network connectivity $\langle k\rangle$ at fixed $p_0=0.05$.
Here, $p_0$ sets the initial failure probability and hence the branching of failure cascades ($p_0=0.05$ is chosen to remain below the supercritical regime and avoid full system-spanning cascades~\cite{brratio2023}). At fixed $\beta=0.03$, the distribution of avalanche sizes $P(S)$ can be reasonably captured by a lognormal distribution with a high-connectivity network ($\langle k\rangle\gtrsim10$),
but transitions to a power-law-like distribution at lower $\langle k\rangle$ [Fig.~\ref{fig4}(b)].
Mapping $\langle k\rangle$ to our physical foam,
we expect this to be set by the mean bubble coordination number, $\langle k\rangle = 2(\langle Z\rangle-1)$~\cite{supp}. While we cannot directly access $\langle Z\rangle$ in our experiments, we use $\langle k\rangle=15$ as a representative connectivity close to that observed in the simulation
($\langle Z\rangle_{sim}\approx8.5$).
We again find a transition from lognormal-like to power-law-like distributions as the dissipation rate $\beta$ is decreased [Fig.~\ref{fig4}(c)].
Varying $\beta$ and $\langle k\rangle$ we map out a state diagram showing the transition from lognormal-like distributions in high-dissipation, high-connectivity systems to power-law-like distributions in low-dissipation, low-connectivity systems [Fig.~\ref{fig4}(d)]. 
In the aged foam bridge, coarsening is expected to increase the mean bubble size relative to the bridge dimensions and reduce the total bubble count, in turn, lowering the mean coordination number $\langle Z\rangle$~\cite{Khakalo_2018_coarseningbubblemodel}.
Likewise, liquid drainage will thin liquid films and borders, reducing the viscous dissipation associated with bubble rearrangements.
The results from our network model suggest that these combined effects drive the observed transition from lognormal to power-law-like forms of $P(\Delta F)$ in aged foams.

Our findings place foam dynamics within the broader context of intermittent deformation in disordered materials. Avalanche-like rearrangements with power-law statistics have been widely reported in systems near the jamming transition, including granular media, emulsions, and amorphous solids~\cite{granularaval, PhysRevLett.105.035501, RevModPhys.90.045006,oxfchapter}, where long-range stress redistribution leads to scale-free behavior in certain regimes. However, recent studies have shown that apparent scale-free behavior in such systems can often be equally well described by lognormal statistics~\cite{scalefreerare,doi:10.1137/070710111}, reflecting underlying multiplicative processes rather than true criticality. The lognormal distributions observed here in wet foams are consistent with this emerging perspective. This interpretation is further supported by parallels with biological and networked systems, such as cell cytoskeleton dynamics and neural activity, where intermittent events and avalanche statistics also arise from stress or signal propagation on heterogeneous, dissipative networks~\cite{10.3389/fams.2020.613962, neuronaval}. 
In conclusion, our study establishes foam bridge breakup as a clean experimental realization of avalanche dynamics in a driven disordered material. The direct link between force drops and local bubble rearrangements provides new insight into foam rheology at the mesoscale, bridging conventional bulk rheology and single-bubble dynamics. We have demonstrated that our liquid bridge tensiometry can uncover subtle changes associated with aging in an aqueous SDS-based foam. This approach opens a new window to explore how differing surfactants influence foam rheology through changing bubble interactions and mobility, a long-standing challenge in the physics of foams.

\begin{acknowledgments}
The authors thank the Engineering and Physical Sciences Research Council (EPSRC) for funding this research through a PhD studentship (SOFI2 CDT; Grant No.: EP/S023631/1 - 2908437). For the purpose of open access, the authors have applied a Creative Commons Attribution (CC BY) license to any Author Accepted Manuscript version arising from this submission.
\end{acknowledgments}

The data plotted in this work are available at~\cite{dataset}.

\nocite{*}

\bibliography{main}

\end{document}